\documentclass[11pt]{article}
\usepackage[a4paper,margin=1in]{geometry}
\usepackage{microtype}
\usepackage{amsmath,amssymb,graphicx,booktabs,hyperref}
\newcommand{\id}{\mathbf{1}}
\newcommand{\tr}{\operatorname{Tr}}
\newcommand{\sgn}{\operatorname{sgn}}
\title{\textbf{An Exactly Solvable Oscillator Realization of E91: Bell-Correlation Degradation under a von Neumann Eavesdropping Attack}}
\author{S. P. Sorella\\[2mm]
\small Instituto de F\'isica Armando Dias Tavares\\
\small Universidade do Estado do Rio de Janeiro, UERJ\\
\small Rua S\~ao Francisco Xavier 524, 20550-900 Maracan\~a, Rio de Janeiro, Brazil\\
\small \href{mailto:silvio.sorella@fis.uerj.br}{\texttt{silvio.sorella@fis.uerj.br}}}
\date{}
\begin{document}
\maketitle
\begin{abstract}
We investigate an infinite-dimensional realization of the Bell-test component of the E91 quantum key distribution protocol using three harmonic oscillators. Exact local Pauli algebras are generated by the signs of cosines of canonical quadratures, with anticommutativity following from the Weyl relations. The initial entangled state is prepared by projecting the two-oscillator vacuum onto the algebraic singlet sector. Eve is modeled by a third oscillator coupled to Bob's key-basis observable through a von Neumann interaction. The reduced state and Bell--CHSH expectation are evaluated nonperturbatively without truncating the oscillator Hilbert spaces. For a vacuum pointer and fixed settings, $S=\sqrt2(1+e^{-\lambda^2})$, where $\lambda$ is the integrated dimensionless coupling. The fixed violation disappears at finite coupling. Eve's Holevo information is expressed directly in terms of $S$, yielding an operational acceptance criterion and an ideal asymptotic secret-key rate for the specified attack.
\end{abstract}
\section{Introduction}
The E91 protocol~\cite{Ekert} connects entanglement-based key distribution with Bell inequalities~\cite{Bell,CHSH}. Some measurement outcomes are used to test correlations, while compatible settings provide raw key bits. An interaction with an external quantum system can alter the Bell statistics and give an eavesdropper information about the key. A dynamical model makes it possible to examine both effects for a specified attack.

The use of continuous variables in Bell tests has a substantial history. Chen, Pan, Hou and Zhang~\cite{ChenPanHouZhang2002} introduced spin-like observables for bipartite continuous-variable systems and showed how two-mode squeezed states can approach maximal CHSH violation. The pseudospin construction organizes bounded observables into an algebra analogous to that of a spin. It provides a way to formulate dichotomic Bell tests in an infinite-dimensional Hilbert space.

A related direction is continuous-variable quantum cryptography. Marshall and Weedbrook~\cite{MarshallWeedbrook2014} proposed a device-independent scheme based on Gottesman--Kitaev--Preskill encoding of a qubit in a harmonic oscillator. Their proposal shows how discrete-variable cryptographic techniques can be applied to an oscillator encoding. The connection to the present work is the use of a qubit algebra in a continuous-variable setting.

We consider three harmonic oscillators, associated with Alice, Bob and Eve. For Alice and Bob we use the construction of Ref.~\cite{Sorella}, in which the signs of cosines of canonical quadratures define bounded dichotomic observables. Specifically, $Z_j=\sgn(\cos\alpha Q_j)$ and $X_j=\sgn(\cos\beta P_j)$. When $\alpha\beta=(2m+1)\pi$, the Weyl relations imply that these observables anticommute. Together with $Y_j=iX_jZ_j$ they generate an exact Pauli algebra on the full oscillator Hilbert space. No truncation to the lowest two Fock levels is required.

The sign-of-cosine choice is useful because its Fourier harmonics are odd. The corresponding Weyl phases give the anticommutation relation, and bounded Fej\'er approximants provide a controlled route to the sharp observables. The resulting qubit factor is accompanied by a multiplicity space. Projection of the two-oscillator vacuum onto the algebraic singlet sector gives singlet correlations in the qubit factors with a nonzero heralding probability. The preparation is conditional and requires a coherent projection.

The contribution of the present work is to use this realization to follow a particular eavesdropping interaction analytically. Eve's third oscillator acts as a von Neumann pointer coupled to Bob's key observable. For a vacuum pointer the overlap of the two conditional pointer states controls the loss of transverse correlations, while the key-basis anticorrelation is preserved. With the Bell settings held fixed, the resulting CHSH magnitude is $S(\lambda)=\sqrt{2}(1+e^{-\lambda^2})$, as derived in Eq.~\eqref{eq:fixed-chsh}. The same overlap determines Eve's Holevo information, giving an explicit relation between the Bell statistic and her information within this model.

The effective qubit dynamics is dephasing. The distinctive feature here is its exact realization through the signs of cosines of oscillator quadratures, together with the projected singlet and the explicit pointer dynamics. We also discuss the coherent operations needed for a possible laboratory test. The proposal addresses a specified attack with trusted operations. A general device-independent security proof would require additional assumptions and analysis.

Section~\ref{sec:weyl} introduces the Weyl observables. Sections~\ref{sec:singlet} and~\ref{sec:bell-settings} construct the singlet and fix the Bell settings. Sections~\ref{sec:pointer}--\ref{sec:pointer-information} develop the pointer interaction, Bell degradation and information measures. Section~\ref{sec:experiment} discusses an experimental proposal, and Section~\ref{sec:conclusion} concludes.

\section{Weyl operators and exact dichotomic observables}\label{sec:weyl}
We consider three harmonic oscillators, labelled $j=A,B,E$, corresponding to Alice, Bob and Eve. Their dimensionless quadratures obey the canonical commutation relations $[Q_j,P_k]=i\delta_{jk}$, with $\hbar=1$, so that operators belonging to distinct oscillators commute. The basic building blocks of the construction are the Weyl operators
\begin{equation}
 U_j=e^{i\alpha Q_j},\qquad V_j=e^{i\beta P_j},\qquad U_jV_j=e^{-i\alpha\beta}V_jU_j,
\end{equation}
where $\alpha$ and $\beta$ are real parameters. The exchange relation follows from the Baker--Campbell--Hausdorff formula, since the commutator $[i\alpha Q_j,i\beta P_j]=-i\alpha\beta$ is a c-number. Physically, $U_j$ translates the momentum by $\alpha$ and $V_j$ translates the position by $-\beta$; the phase $e^{-i\alpha\beta}$ is the symplectic area enclosed by the two translations.

For the two parties $j=A,B$ we choose real nonzero $\alpha,\beta$ satisfying $\alpha\beta=(2m+1)\pi$, with $m$ an integer. The phase then equals $-1$, and the Weyl operators anticommute, $U_jV_j=-V_jU_j$. More generally, for integers $k$ and $l$ one has $U_j^kV_j^l=(-1)^{kl}V_j^lU_j^k$, so that odd powers anticommute and the remaining pairs commute. This simple sign structure is what allows an exact Pauli algebra to be built inside the infinite-dimensional oscillator Hilbert space. We define the dichotomic observables
\begin{equation}
 Z_j=\sgn(\cos\alpha Q_j),\qquad X_j=\sgn(\cos\beta P_j).
\end{equation}
By the functional calculus, both are bounded self-adjoint operators with spectrum $\{\pm1\}$, that is, involutions. The zeros of the cosine form a discrete set, which carries zero spectral measure for the absolutely continuous spectra of $Q_j$ and $P_j$. The value assigned to the sign function at those points is therefore immaterial. In position representation, $Z_j$ simply multiplies a wave function by $\pm1$ according to the sign of $\cos\alpha q$, while $X_j$ acts in the same way in momentum representation.

The anticommutativity of $Z_j$ and $X_j$ is not obvious from their definitions, and we establish it through the Fourier expansion of the periodic square wave $f(u)=\sgn(\cos u)$,
\begin{equation}
 f(u)=\frac4\pi\sum_{n=0}^\infty\frac{(-1)^n}{2n+1}\cos[(2n+1)u],
\end{equation}
valid at the continuity points. Only odd harmonics appear, because $f(u+\pi)=-f(u)$. Since the partial sums of this series are not uniformly bounded (Gibbs phenomenon), we use instead its Fej\'er means $f_N$. These are convolutions of $f$ with the positive, normalized Fej\'er kernel. Hence $|f_N|\le1$ uniformly in $N$, the $f_N$ still contain only odd harmonics, and $f_N\to f$ at every continuity point, hence almost everywhere. By the spectral theorem and dominated convergence, the operators $f_N(\alpha Q_j)$ and $f_N(\beta P_j)$ converge strongly to $Z_j$ and $X_j$.

Each approximant is a finite linear combination of $\cos(k\alpha Q_j)=(U_j^k+U_j^{-k})/2$ and $\cos(l\beta P_j)=(V_j^l+V_j^{-l})/2$ with $k,l$ odd. By the sign rule above, every such pair of terms anticommutes, including the negative powers. Thus $\{f_N(\alpha Q_j),f_N(\beta P_j)\}=0$ for every $N$. Finally, if $A_N\to A$ and $B_N\to B$ strongly with $\sup_N\|A_N\|<\infty$, then $A_NB_N\to AB$ strongly. Taking the limit of the anticommutator therefore yields
\begin{equation}
 \{Z_j,X_j\}=0,\qquad Z_j^2=X_j^2=\id.
\end{equation}
Introducing $Y_j=iX_jZ_j$, one verifies directly that $Y_j$ is self-adjoint, that $Y_j^2=\id$, and that $X_jY_j=iZ_j$, $Y_jZ_j=iX_j$, $Z_jX_j=iY_j$. Equivalently,
\begin{equation}
 \sigma_j^\mu\sigma_j^\nu=\delta_{\mu\nu}\id+i\epsilon_{\mu\nu\rho}\sigma_j^\rho,\qquad \boldsymbol\sigma_j=(X_j,Y_j,Z_j).
\end{equation}
This is an exact Pauli algebra; no truncation of the oscillator Hilbert space has been made.

The algebra induces a natural tensor-product structure. Let $\mathcal H_j^\pm$ denote the eigenspaces of $Z_j$ with eigenvalues $\pm1$. Since $X_j$ anticommutes with $Z_j$ and squares to one, it maps $\mathcal H_j^+$ unitarily onto $\mathcal H_j^-$. Setting $\mathcal K_j=\mathcal H_j^+$ and identifying $|+\rangle\otimes k$ with $k$ and $|-\rangle\otimes k$ with $X_jk$, one obtains
\begin{equation}
 \mathcal H_j\simeq\mathbb C^2\otimes\mathcal K_j,\qquad \sigma_j^\mu\simeq\sigma^\mu\otimes\id_{\mathcal K_j}.
\end{equation}
The Pauli operators act on an embedded qubit, while the infinite-dimensional multiplicity space $\mathcal K_j$ is left untouched. All the qubit manipulations below take place in this embedded factor.

\section{The singlet from the oscillator vacuum}\label{sec:singlet}
The initial state of Alice and Bob is the two-oscillator vacuum $|\Omega\rangle=|0_A\rangle|0_B\rangle$. This state is a product and is therefore not entangled. To obtain a singlet, we project it onto the algebraic singlet sector with
\begin{equation}
 \Pi_-=\tfrac14(\id-X_AX_B-Y_AY_B-Z_AZ_B).
\end{equation}
In the decomposition of Section~\ref{sec:weyl}, $\Pi_-=|s\rangle\langle s|\otimes\id_{\mathcal K_A\otimes\mathcal K_B}$, where $|s\rangle=(|+-\rangle-|-+\rangle)/\sqrt2$ is the ordinary singlet of the embedded qubits. Following Ref.~\cite{Sorella}, provided that
\begin{equation}
 p_-=\langle\Omega|\Pi_-|\Omega\rangle>0,
\end{equation}
we define the normalized state
\begin{equation}
 |\Psi_-\rangle=p_-^{-1/2}\Pi_-|\Omega\rangle.
\end{equation}
Operationally, $p_-$ is the success probability of a heralded preparation that retains only the singlet outcome.

The value of $p_-$ follows from the product structure of the vacuum. For identical choices of $\alpha,\beta$ on both oscillators, each two-party expectation factorizes, $\langle\Omega|\sigma_A^\mu\sigma_B^\mu|\Omega\rangle=r_\mu^2$, with $r_\mu=\langle0|\sigma^\mu|0\rangle$ the Bloch vector of the embedded qubit in the single-oscillator vacuum. Hence
\begin{equation}
 p_-=\frac{1-|\mathbf r|^2}{4}.
\end{equation}
The projection succeeds if and only if the embedded qubit of a single vacuum is mixed, $|\mathbf r|<1$. This can be shown directly for every admissible choice $\alpha\beta=(2m+1)\pi$. First, $\langle Y\rangle=0$. In position representation the vacuum wave function $\psi_0$ is real. $Z$ is multiplication by a real function, and $X$ is an even real function of $P=-i\,d/dq$, so both preserve real functions. By contrast, $Y=iXZ$ maps real functions into purely imaginary ones, and its real expectation value must vanish. Suppose now that the embedded qubit were pure. Then $|\mathbf r|=1$ and the vacuum would be an eigenvector of $r_xX+r_zZ$ with eigenvalue one. If $r_x=0$, this would require $Z\psi_0=\pm\psi_0$, which is impossible because the Gaussian is nonzero in both sign sectors of $Z$. If $r_x\ne0$, it would imply
\begin{equation}
 X\psi_0=\frac{1-r_z\sgn(\cos\alpha q)}{r_x}\,\psi_0.
\end{equation}
The left side is a continuous function of $q$, since its Fourier transform, the bounded square wave times a Gaussian, is integrable. The right side jumps at the zeros of $\cos\alpha q$ whenever $r_z\ne0$.

It remains to show that $r_z\ne0$. Using the Fourier series and the vacuum characteristic function $\langle0|e^{ik\alpha Q}|0\rangle=e^{-k^2\alpha^2\langle Q^2\rangle/2}=e^{-k^2\alpha^2/4}$, one finds
\begin{equation}
 r_z=\frac4\pi\sum_{n=0}^\infty\frac{(-1)^n}{2n+1}\,e^{-(2n+1)^2\alpha^2/4}.
\end{equation}
This is an alternating series with strictly decreasing terms, and it is therefore strictly positive for every finite $\alpha\ne0$. Purity is excluded, and $p_->0$. For the symmetric choice $\alpha=\beta=\sqrt\pi$, the invariance of the vacuum under the Fourier transform gives $r_x=r_z\simeq0.580$, so that $p_-\simeq0.0817$.

The structure of the projected state is transparent in the decomposition $\mathcal H_A\otimes\mathcal H_B\simeq\mathbb C^2\otimes\mathbb C^2\otimes\mathcal K_A\otimes\mathcal K_B$. Since $\Pi_-$ projects onto $|s\rangle$ in the qubit factor and acts as the identity elsewhere, the projected vector is $|s\rangle$ times the partial inner product $\langle s|\Omega\rangle$, a vector in $\mathcal K_A\otimes\mathcal K_B$ of squared norm $p_-$. After normalization,
\begin{equation}
 |\Psi_-\rangle=|s\rangle\otimes|\kappa\rangle,\qquad |\kappa\rangle=p_-^{-1/2}\langle s|\Omega\rangle.
\end{equation}
All Pauli expectation values are therefore those of the ideal singlet,
\begin{equation}
 \langle\sigma_A^\mu\sigma_B^\nu\rangle=-\delta_{\mu\nu},\qquad \langle\sigma_j^\mu\rangle=0.
\end{equation}
We stress that the embedded basis labels $+$ and $-$ refer to the eigenspaces of $Z_j$. They are not the first two oscillator Fock levels, and every state involved has support on infinitely many Fock states.

\section{Fixed Bell settings}\label{sec:bell-settings}
The Bell test uses two dichotomic observables per party, chosen once and for all:
\begin{equation}
 A_0=Z_A,\quad A_1=X_A,\quad B_0=(Z_B+X_B)/\sqrt2,\quad B_1=(Z_B-X_B)/\sqrt2.
\end{equation}
Each setting squares to the identity. For Bob's settings this follows from the anticommutation relation, since $B_{0,1}^2=(Z_B^2+X_B^2\pm\{Z_B,X_B\})/2=\id$. Each setting is therefore a genuine $\pm1$-valued measurement. Geometrically, Alice measures along the $z$ and $x$ axes of her embedded Bloch sphere, while Bob measures along the two bisectors of the $zx$ plane. These are the standard optimal settings for the singlet. The CHSH operator is
\begin{equation}
 \mathcal B=A_0(B_0+B_1)+A_1(B_0-B_1)=\sqrt2(Z_AZ_B+X_AX_B).
\end{equation}
Any local hidden-variable model obeys $|\langle\mathcal B\rangle|\le2$. Inserting the singlet correlations $\langle Z_AZ_B\rangle=\langle X_AX_B\rangle=-1$ gives $\langle\mathcal B\rangle=-2\sqrt2$, which saturates Tsirelson's bound~\cite{Tsirelson}.

The settings are held fixed for all subsequent coupling strengths, and the same operator $\mathcal B$ is evaluated in the disturbed state. In addition, $A_0=Z_A$ together with a measurement of $Z_B$ by Bob defines the key basis. In the unperturbed singlet these outcomes are perfectly anticorrelated, and Bob obtains Alice's bit by flipping his own. The coexistence of this key basis with the transverse Bell settings is the essential structure of E91.

\section{Eve as a von Neumann pointer}\label{sec:pointer}
Eve uses a third oscillator as a quantum pointer, prepared in its ground state $|0_E\rangle$. Following von Neumann's measurement model, she couples the momentum of the pointer to Bob's key-basis observable. In the impulsive regime we neglect the free oscillator evolution during the short measurement pulse and take
\begin{equation}
 H_I(t)=g(t)Z_B\otimes P_E,\qquad \lambda(t)=\int_0^t g(s)\,ds.
\end{equation}
Since $Z_B$ is a bounded involution, $H_I(t)$ is self-adjoint on the natural domain of $P_E$. Moreover, $[H_I(t),H_I(t')]=0$ for all $t,t'$, so time ordering is trivial and the evolution depends on the pulse profile only through the integrated coupling $\lambda$. Using $Z_B^2=\id$ and the spectral projections $\Pi_\pm^B=(\id\pm Z_B)/2$, the exponential splits into two branches:
\begin{align}
 U_I&=e^{-i\lambda Z_BP_E}\\
 &=\Pi_+^B\otimes e^{-i\lambda P_E}+\Pi_-^B\otimes e^{i\lambda P_E}.
\end{align}
Identities on untouched subsystems are implicit. The interaction is thus a controlled displacement: the pointer is translated in position by $+\lambda$ or $-\lambda$ according to the sign of $Z_B$. For $D(a)=e^{-iaP_E}$, the identity $D(a)^\dagger Q_E D(a)=Q_E+a$ means that the state $D(a)|0_E\rangle$ has position mean $a$. The two pointer states
\begin{equation}
 |e_\pm\rangle=e^{\mp i\lambda P_E}|0_E\rangle
\end{equation}
are therefore Gaussian wave packets with position means $\pm\lambda$ and variance $1/2$. Applying $U_I$ to $|\Psi_-\rangle|0_E\rangle$, the term with Bob in $|-\rangle$ drives the pointer to $|e_-\rangle$, and the term with Bob in $|+\rangle$ drives it to $|e_+\rangle$. The joint evolved state is
\begin{equation}
 |\Phi\rangle=\frac{|+-\rangle|e_-\rangle-|-+\rangle|e_+\rangle}{\sqrt2}\otimes|\kappa\rangle.
\end{equation}
The pointer has become entangled with the embedded qubits and carries a record of Bob's $Z_B$ outcome. The multiplicity vector $|\kappa\rangle$ is not affected. The quality of the record is set by the overlap of the pointer states, which follows from the vacuum characteristic function $\langle0_E|e^{isP_E}|0_E\rangle=e^{-s^2\langle P_E^2\rangle/2}=e^{-s^2/4}$ at $s=2\lambda$:
\begin{equation}
 \gamma=\langle e_+|e_-\rangle=\langle0_E|e^{2i\lambda P_E}|0_E\rangle=e^{-\lambda^2}.
\end{equation}
The displacement magnitude $|\lambda|$ should be compared with the vacuum position spread $1/\sqrt2$. For $|\lambda|\ll1$ the two packets overlap almost completely and the measurement is weak. For $|\lambda|\gg1$ the packets are nearly orthogonal and Eve's measurement of $Z_B$ approaches a projective measurement. Their overlap is positive at every finite coupling and vanishes only as $|\lambda|\to\infty$. More generally, a centered Gaussian pointer with momentum variance $v_P$ gives $\gamma=e^{-2v_P\lambda^2}$. A squeezed pointer with larger $v_P$ thus acquires information faster for a given coupling. These formulas are exact for the specified pulse Hamiltonian. They do not describe arbitrary simultaneous free oscillator dynamics.

\section{Reduced state and correlation tensor}\label{sec:reduced-state}
Alice and Bob have no access to the pointer, and their state is obtained by tracing over Eve. In the expansion of $|\Phi\rangle\langle\Phi|$, the diagonal terms carry $\langle e_\pm|e_\pm\rangle=1$, while the coherences between $|+-\rangle$ and $|-+\rangle$ are multiplied by $\langle e_+|e_-\rangle=\gamma$. In the ordered basis $++,+-,-+,--$, the embedded two-qubit density matrix is therefore
\begin{equation}
 \rho_{AB}^{\rm alg}=\frac12\begin{pmatrix}0&0&0&0\\0&1&-\gamma&0\\0&-\gamma&1&0\\0&0&0&0\end{pmatrix}.
\end{equation}
The full oscillator reduced state is $\rho_{AB}^{\rm alg}\otimes|\kappa\rangle\langle\kappa|$ in the Pauli representation. The populations, which determine the key-basis statistics, are unchanged. Only the coherence that distinguishes the singlet from the triplet is reduced. Equivalently, Eve's interaction acts on Bob's embedded qubit as the dephasing channel
\begin{equation}
 \mathcal E_B(\rho)=\frac{1+\gamma}{2}\rho+\frac{1-\gamma}{2}Z_B\rho Z_B.
\end{equation}
Its dual, which acts on observables, leaves $Z_B$ invariant and multiplies $X_B$ and $Y_B$ by $\gamma$, since $Z_BX_BZ_B=-X_B$ and $Z_BY_BZ_B=-Y_B$. In Bloch form,
\begin{equation}
 \rho_{AB}^{\rm alg}=\frac14\left(\id-\gamma X_AX_B-\gamma Y_AY_B-Z_AZ_B\right).
\end{equation}
The correlation tensor $T_{\mu\nu}=\tr(\rho_{AB}^{\rm alg}\sigma^\mu\otimes\sigma^\nu)$ is therefore
\begin{equation}
 T=\operatorname{diag}(-\gamma,-\gamma,-1)
\end{equation}
in the $X,Y,Z$ order, and all one-party Pauli expectations vanish. The interaction is invisible in the $Z_AZ_B$ correlation and appears only in the transverse correlations.

The same state can be read as a mixture of the singlet and the $m=0$ triplet $(|+-\rangle+|-+\rangle)/\sqrt2$, with weights $(1+\gamma)/2$ and $(1-\gamma)/2$, respectively. Its partial transpose moves the coherence $-\gamma/2$ into the $\{++,--\}$ block and has eigenvalues $1/2,1/2,\gamma/2,-\gamma/2$. By the Peres--Horodecki criterion~\cite{Peres,Horodecki96}, the embedded state remains entangled for every finite pulse, with negativity $\gamma/2$. Entanglement disappears only asymptotically as $\lambda\to\infty$. Whether a Bell violation persists is a separate question, and it depends on the settings used, as we now show.

\section{Exact degradation of the fixed CHSH test}\label{sec:chsh}
\begin{figure}[ht]
\centering\includegraphics[width=.78\linewidth]{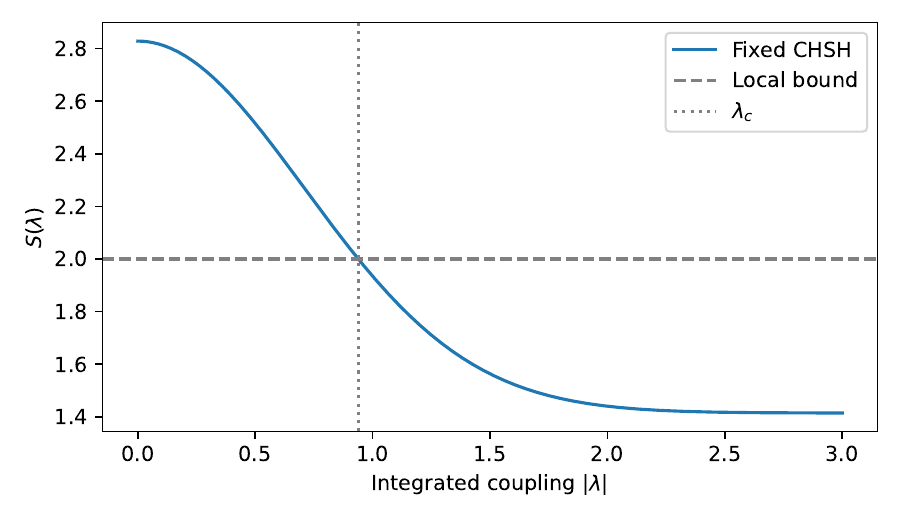}
\caption{Exact CHSH magnitude for the fixed settings. The horizontal line marks the local bound, and the intersection defines the critical pulse strength.}\label{fig:chsh}\end{figure}

Since $\mathcal B=\sqrt2(Z_AZ_B+X_AX_B)$, its expectation value involves only the $zz$ and $xx$ entries of the correlation tensor: $\tr(\rho_{AB}^{\rm alg}\mathcal B)=\sqrt2(T_{zz}+T_{xx})=-\sqrt2(1+\gamma)$. This yields the central result, displayed in Figure~\ref{fig:chsh}:
\begin{equation}
 \boxed{S(\lambda)=|\tr(\rho_{AB}^{\rm alg}\mathcal B)|=\sqrt2(1+e^{-\lambda^2})\label{eq:fixed-chsh}.}
\end{equation}
The two terms have a clear interpretation. The first, $\sqrt2$, comes from the key-basis correlation $Z_AZ_B$, which Eve's interaction does not disturb. The second, $\sqrt2\,e^{-\lambda^2}$, comes from the transverse correlation $X_AX_B$, which is suppressed by the pointer overlap. For constant $g$, $\lambda=gt$. For positive $\lambda$ the derivative $-2\sqrt2\lambda e^{-\lambda^2}$ is negative, so $S$ decreases monotonically. At small coupling, $S=2\sqrt2-\sqrt2\lambda^2+O(\lambda^4)$, and the leading loss is quadratic in the coupling, as expected for a weak measurement. The fixed test reaches the local bound $S=2$ when $e^{-\lambda^2}=\sqrt2-1$, that is, at
\begin{equation}
 \lambda_c=\sqrt{-\ln(\sqrt2-1)}=\sqrt{\ln(1+\sqrt2)}\simeq0.9388.
\end{equation}
The fixed test therefore violates CHSH precisely for $|\lambda|<\lambda_c$, and it approaches $\sqrt2$ at large coupling, the value carried by the undisturbed key-basis term alone.

The existence of a finite $\lambda_c$ must be distinguished from a loss of nonlocality. By the Horodecki criterion \cite{Horodecki}, the maximal CHSH value of a two-qubit state, optimized over all settings, is $2\sqrt{t_1^2+t_2^2}$, where $t_1^2$ and $t_2^2$ are the two largest eigenvalues of $T^{\rm T}T$. Here $t_1^2+t_2^2=1+\gamma^2$, so the optimized value $2\sqrt{1+e^{-2\lambda^2}}$ exceeds $2$ for every finite $\lambda$. For $\gamma<1$, the optimal Bob settings are $(Z_B\cos\theta\pm X_B\sin\theta)$ with $\tan\theta=\gamma$, so they progressively align with the undisturbed $z$ axis. Such a reoptimization, however, would require knowledge of the attack and would turn the test into a different observable. It does not enter our protocol, in which the settings are fixed before the interaction. The crossing at $\lambda_c$ thus signals that the original Bell test can no longer certify nonlocality. It does not mean that the local bound has changed or that the state has become local.

\section{Information acquired by Eve and key-basis disturbance}\label{sec:pointer-information}
We now turn from the Bell test to the key itself. Since the interaction $U_I$ commutes with $Z_B$, it is a quantum nondemolition coupling for Bob's key-basis observable. The populations of $\rho_{AB}^{\rm alg}$ are unchanged, and on rounds in which both parties measure $Z$ their outcomes remain perfectly anticorrelated, $T_{zz}=-1$. Bob flips his bit and obtains a raw key with zero ideal bit error rate. A bit-error check in the key basis alone would therefore detect nothing.

This absence of errors does not imply secrecy. Conditioned on Bob's outcome $z_B=\pm1$, the pointer is left in the state $|e_\pm\rangle$, and these states become increasingly distinguishable as $\lambda$ grows. The two outcomes are equiprobable. By the Helstrom bound \cite{Helstrom}, Eve's optimal single-copy probability of guessing Bob's bit is $\frac12(1+D)$, where $D=\sqrt{1-|\langle e_+|e_-\rangle|^2}$ is the trace distance between the two pure pointer states. Hence
\begin{equation}
 p_{\rm guess}=\frac12\left(1+\sqrt{1-\gamma^2}\right).
\end{equation}
For weak coupling, $p_{\rm guess}\simeq\frac12+|\lambda|/\sqrt2$, while $p_{\rm guess}\to1$ when the packets separate. A simpler strategy is to read the sign of the pointer position, which gives the success probability $\frac12[1+\operatorname{erf}(|\lambda|)]$. This is below the Helstrom value for finite nonzero coupling but has the same qualitative behavior.

A complementary, measurement-independent quantity is the Holevo information of the ensemble $\{\frac12,|e_+\rangle;\frac12,|e_-\rangle\}$. The average pointer state $\bar\rho_E=\frac12(|e_+\rangle\langle e_+|+|e_-\rangle\langle e_-|)$ has rank two for nonzero coupling. Its eigenvectors are the normalized symmetric and antisymmetric combinations, with eigenvalues $(1\pm\gamma)/2$. Since the conditional states are pure,
\begin{equation}
 \chi(Z_B:E)=h_2((1+\gamma)/2),\label{eq:holevo}
\end{equation}
where $h_2(p)=-p\log_2p-(1-p)\log_2(1-p)$ is the binary entropy. The Holevo quantity bounds the classical information obtainable by measurements on Eve's quantum record. It grows from zero at $\lambda=0$ to one bit in the idealized limit $|\lambda|\to\infty$.

\begin{figure}[!ht]
 \centering
 \includegraphics[width=.70\linewidth]{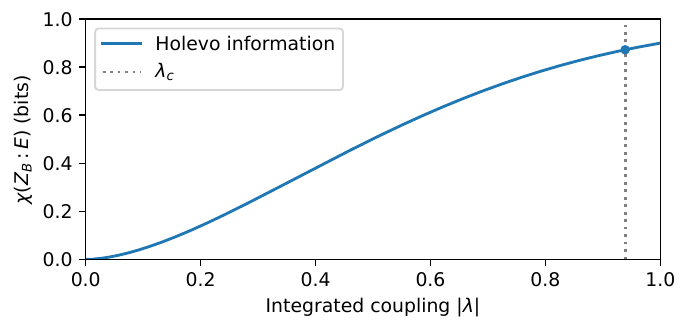}
 \caption{Holevo information per raw-key bit for $0\leq|\lambda|\leq1$. The dotted line marks $\lambda_c\simeq0.9388$, where the fixed CHSH test reaches the local bound.}
 \label{fig:holevo}
\end{figure}

The interval $0\leq|\lambda|\leq1$ in Fig.~\ref{fig:holevo} contains the entire positive-coupling region in which the fixed Bell test violates CHSH, as well as the onset of its failure. Substantial information can thus be acquired at finite coupling while a Bell violation is still present. For the vacuum pointer, the mean energy increase is $\Delta E_E=\hbar\omega_E\lambda^2/2$, where $\omega_E$ denotes its oscillator frequency. The infinite-coupling limit is therefore an idealization requiring unbounded pointer energy, rather than a necessary condition for significant information leakage.

The interaction is revealed in the transverse basis. When both parties measure $X$, the singlet would again give perfect anticorrelation. The disturbed state instead has $\langle X_AX_B\rangle=-\gamma$, so the probability of equal outcomes, which is the error rate relative to perfect anticorrelation, is
\begin{equation}
 e_X=\frac{1+\langle X_AX_B\rangle}{2}=\frac{1-\gamma}{2}.
\end{equation}
Eliminating $\gamma$ yields an explicit information--disturbance relation,
\begin{equation}
 p_{\rm guess}=\frac12+\sqrt{e_X(1-e_X)}.
\end{equation}
Any information Eve gains about the key basis is paid for by errors in the conjugate basis. At the critical coupling one finds $e_X\simeq0.293$, $p_{\rm guess}\simeq0.955$ and $\chi\simeq0.872$ bits. For independent repetitions and optimal individual measurements, Eve would correctly guess about 955 out of 1000 raw-key bits on average near this coupling, despite the absence of errors between Alice and Bob in the key basis. This does not imply knowledge of the final key after privacy amplification.

\subsection{An operational acceptance criterion based on the Holevo information}
Eliminating the pointer overlap between Eqs.~\eqref{eq:fixed-chsh} and \eqref{eq:holevo}, one obtains
\begin{equation}
 \chi(S)=h_2\!\left(\frac{S}{2\sqrt2}\right),
 \qquad \sqrt2\leq S\leq 2\sqrt2.\tag{32a}\label{eq:holevo-chsh}
\end{equation}
The lower endpoint is understood as a limit. Alice and Bob need not know Eve's integrated coupling to infer her Holevo information within the specified model. They may prescribe a maximum tolerable Holevo quantity $\chi_*$ and require both a fixed-setting Bell violation and $S\geq S_*$. On the decreasing branch of $h_2$, let $p_*\in[1/2,1]$ satisfy $h_2(p_*)=\chi_*$. Then $S_*=2\sqrt2\,p_*$. For example, $\chi_*=0.10$ bits requires $S_*\simeq2.792$ (equivalently $|\lambda|\lesssim0.162$). A conservative lower confidence bound on $S$, not its point estimate, should be compared with the acceptance threshold. If the criterion fails, the prescribed protocol aborts.

For independent identical repetitions of the specified attack, with trusted preparation and measurements, the one-way Devetak--Winter achievable rate~\cite{DevetakWinter} per sifted raw-key bit is
\begin{equation}
 r_{\rm DW}=H(Z_B|E)-H(Z_B|Z_A)
 =1-\chi(Z_B:E)
 =1-h_2\!\left(\frac{S}{2\sqrt2}\right).\tag{32b}\label{eq:key-rate}
\end{equation}
Here $Z_A,Z_B$ denote classical outcomes, with Bob's bit flip understood. The first conditional entropy follows from the classical--quantum pointer ensemble, and the second vanishes because the key-basis anticorrelation is perfect. At the fixed-test threshold $S=2$, the ideal rate is approximately $0.128$ secret bits per raw-key bit. It remains positive for every finite $\lambda$, although the chosen Bell acceptance rule may reject the data. This is not a device-independent key-rate claim.

\paragraph{Privacy amplification.} After parameter estimation and reconciliation, Alice and Bob can apply a publicly chosen two-universal hash~\cite{RennerKonig}, for example a uniformly random binary Toeplitz matrix $T$ of size $\ell\times n$, independent of the raw string $k\in\mathbb F_2^n$. The final key is
\begin{equation}
 k_{\rm sec}=Tk\pmod{2},\qquad
 (k_{\rm sec})_i=\bigoplus_{j=1}^{n}T_{ij}k_j.\tag{32c}\label{eq:privacy-amplification}
\end{equation}
Each output bit is an XOR of selected input bits. The matrix seed can be announced over an authenticated public channel; it need not be secret. Security follows from two-universal hashing against quantum side information, not from XOR alone. For large $n$ in the ideal independent identical model, any rate strictly below $r_{\rm DW}$ is achievable with vanishing secrecy error. Thus, for $\chi=0.2$, the asymptotic fraction approaches $0.8$; this is not a finite-block guarantee. For finite blocks, the quantum leftover hash lemma bounds the output length using the smooth conditional min-entropy given Eve's quantum record and the public transcript, with a further security margin. Parameter-estimation uncertainty, reconciliation and verification leakage, and authentication costs must be accounted for separately.

The fixed-setting Bell violation, entanglement and achievable key rate are distinct: the fixed test fails at $\lambda_c$, whereas the embedded state remains entangled and the ideal attack-specific rate remains positive for every finite coupling. A complete E91 security theorem would require a broader adversarial model; neither the critical coupling nor the illustrative acceptance threshold is a universal secret-key threshold.

\section{Possible experimental proposal}\label{sec:experiment}
\subsection{Experimental precedents}
Three independent experimental developments motivate an implementation of the present oscillator model. Fl\"uhmann et al.~\cite{Fluhmann2018} performed sequential modular position and momentum measurements on the motional oscillator of a trapped ion, using state-dependent displacements and heralded nondestructive readout. Their experiment establishes control over periodic functions of conjugate quadratures, although it does not implement the sharp square-wave projectors used here. Fl\"uhmann and Home~\cite{Fluhmann2020} subsequently demonstrated direct characteristic-function tomography of a trapped-ion oscillator. Access to the real and imaginary parts of displacement expectations provides access to the cosine and sine harmonics entering our observables. Finally, Thearle et al.~\cite{Thearle2018} reported a CHSH value of $2.31\pm0.02$ using homodyne detection on a four-mode optical entangled state. Their measurement and correlation construction differs from ours; it demonstrates the relevance of continuous-variable detection to Bell tests, not the realization of the present sign-of-cosine protocol.

\subsection{Three-mode architecture and measurement settings}
A possible proof-of-principle platform consists of three independently addressable motional modes of trapped ions, with internal electronic states serving as ancillary qubits. Alternatively, optical modes with homodyne readout and suitable non-Gaussian coherent control may be considered. The modes $A$ and $B$ carry the embedded Pauli algebras, while $E$ is prepared close to its ground state. In dimensionless units one may choose $\alpha=\beta=\sqrt\pi$. A homodyne measurement of $Q_j$ followed by the assignment $z=\sgn(\cos\alpha q)$ realizes the statistics of $Z_j$; the corresponding momentum measurement gives $X_j$. Finite resolution near the bin boundaries must be calibrated. In particular, destructive quadrature readout followed by classical binning does not realize a coherent modular gate or a nondestructive projection.

The singlet preparation may be attempted by sequential heralded measurements of the commuting stabilizers $Z_AZ_B$ and $X_AX_B$, retaining the joint outcome $(-1,-1)$. Their joint projector is exactly $\Pi_-$, since $(Z_AZ_B)(X_AX_B)=-Y_AY_B$. An ancillary qubit and controlled stabilizer operations would be required; independent local readouts would generally destroy the desired coherence. The herald must precede the random Bell-setting choices, and the success probability and preparation fidelity must be recorded.

For Bob's two Bell settings, a coherent rotation of the embedded qubit is required. With $R_y(\theta)=\exp(-i\theta Y_B/2)$, one has $R_y(\theta)Z_BR_y(\theta)^\dagger=Z_B\cos\theta+X_B\sin\theta$. Applying $R_y(\theta)$ to the state before the readout measures $R_y(\theta)^\dagger Z_B R_y(\theta)=Z_B\cos\theta-X_B\sin\theta$. Thus $R_y(-\pi/4)$ followed by a $Z_B$ readout implements $B_0$, and $R_y(+\pi/4)$ followed by the same readout implements $B_1$. Such a rotation is not in general an ordinary oscillator phase-space rotation. Its synthesis is an additional experimental task.

\subsection{Controlled eavesdropping and experimental signature}
The central operation is a conditional displacement of mode $E$ controlled by the modular sign of Bob's quadrature. A possible route is coherent synthesis of the finite Fej\'er approximation\footnote{In relativistic scalar quantum field theory, a normalized Fej\'er polynomial of degree 511 yielded a CHSH value of $2.80027$ at nonzero spectral bandwidth~\cite{FiniteWeyl2026}. Here the same type of finite Weyl expansion approximates the coupling between Bob's oscillator and Eve's pointer. At weak pointer coupling, we expect near-Tsirelson values when the cutoffs used in state preparation and Bell measurements are sufficiently large.}
\begin{equation}
 Z_{B,N}=\frac4\pi\sum_{\substack{k\leq N\\k\ {\rm odd}}}
 \left(1-\frac{k}{N+1}\right)\frac{(-1)^{(k-1)/2}}{k}\cos(k\alpha Q_B).
\end{equation}
The target gate is $\exp(-i\lambda Z_{B,N}P_E)$. Since the harmonics are commuting functions of $Q_B$, their ideal conditional-displacement gates can be composed without a Trotter error. Each such gate still requires a coherent interaction between modes, not merely tomography of a Weyl expectation. The bounded approximants converge strongly to $Z_B$; for fixed input states the resulting unitaries converge strongly to the ideal pulse, by the spectral theorem and dominated convergence. A finite harmonic cutoff, heating, pulse imperfections and finite detector resolution will modify the measured curve. Sharp modular projections can also entail large oscillator energy costs, so the attainable preparation and gate fidelity must be assessed at finite resolution.

At each calibrated coupling $\lambda$, repeat the four randomly selected Bell-setting pairs and estimate their binary correlations without changing the settings. Independently measure the conditional pointer distributions, expected in the ideal model to have means $\pm\lambda$ and variance $1/2$. The experimental benchmark is the joint observation of $S(\lambda)=\sqrt2(1+e^{-\lambda^2})$, the transverse error probability $(1-e^{-\lambda^2})/2$, and the undisturbed $Z$-basis anticorrelation. Measuring the pointer distributions provides an independent check of the displacement model, although their position readout need not attain the Helstrom discrimination bound. A scan across $\lambda_c\simeq0.9388$ would directly test the predicted loss of violation for the fixed settings.

This proposal is a laboratory simulation of a specified E91 attack. It is not a demonstrated implementation, a loophole-free Bell experiment, or a complete secure communication system. In particular, the coherent modular rotations, heralded state preparation and intermode sign-controlled displacement remain to be engineered. A distributed implementation would additionally require separated measurement stations and appropriate treatment of losses and security assumptions.

\section{Conclusion}\label{sec:conclusion}
We have presented an exact oscillator model of an E91-type Bell test disturbed by a quantum eavesdropper. Signs of cosines of canonical quadratures yield exact Pauli generators without a Fock-space cutoff; projection of the oscillator vacuum prepares the embedded singlet. A von Neumann coupling to a third oscillator produces Gaussian dephasing and an exact fixed-setting CHSH law. The Holevo information can be inferred directly from this statistic within the model, yielding an operational acceptance criterion and an ideal asymptotic Devetak--Winter rate. The fixed Bell violation disappears at finite coupling, while embedded entanglement and the attack-specific ideal key rate persist for every finite coupling. This is not a universal E91 security claim. Extensions include finite-duration pulses, alternative pointer preparations, energy costs and a broader security analysis.

\section*{Acknowledgments}

The author gratefully acknowledges financial support from CNPq.

\section*{Use of AI}
The author developed the complete analytical framework of this work.
OpenAI's Codex (GPT Sol) and Anthropic's Claude (Opus 5.5) were used to assist
with editing the text and with the numerical implementation. The
numerical results were obtained through a two-stage procedure: an
initial implementation developed with assistance from Codex (GPT Sol) was
subsequently checked independently with assistance from Claude
(Opus 5.5). The reported numerical results were retained only after
the two stages agreed at the precision reported in this article.
The author reviewed the analytical arguments and final text and
assessed the numerical results for consistency with the analytical
framework and agreement between the two computational stages.
The author takes full
responsibility for the content of this work.

\section*{Data Availability}
The numerical data, figures, and code used to reproduce the CHSH and Holevo curves are available in the E91 Quantum Mechanics repository on GitHub at
\url{https://github.com/silviosorella-web/E91-Quantum-Mechanics}.

\end{document}